# ASTRA Mission Concept Description

# **A Gamma-ray Observatory**

**Authors:** The Gamma-ray Science Interest Group, Manel Errando (Washington University, St. Louis), Cori Fletcher (USRA, cfletcher@usra.edu)**,** Sylvain Guiriec (George Washington University, sguiriec@email.gwu.edu), Tiffany Lewis (Michigan Tech, tiffanyl@mtu.edu), Jeremy S. Perkins (NASA GSFC, jeremy.s.perkins@nasa.gov)

*For PhysPAG*

**Gamma-SIG Endorsors (256):** Aaron C. Trigg (NPP: MSFC), Abe Falcone (Penn State University), Abhishek Desai (SURA/ NASA GSFC), Adam Goldstein (USRA), Adithiya Dinesh (UCM), Adrien Laviron (NPP, NASA GSFC/ORAU), Alessandro De Angelis (Padua University), Alex Cooper (Oxford), Alexander Moiseev (CRESST/UMCP/GSFC), Alexandre Marcowith (Laboratoire Univers & Particule de Montpellier), Alexis Coleiro (APC Université Paris Cité), Alice K. Harding (LANL), Almudena Arcones (TU Darmstadt and GSI), Amy Lien (University of Tampa), Andrea Adelfio (DESY), Andrea Belfiore (INAF OAR), Andreas Zoglauer (SSL / UC Berkeley), Andrew C. Barnett (Northeastern), Andrew Chen (University of the Witwatersrand), Andrew W. Strong (Max-Planck Institute for extraterrestrial Physics, Garching, Munich, Germany, Andrey Timokhin (University of Zielona Gora), Arathi Suraj (Northeastern U), Aravind Valluvan (UC San Diego), Atul Kedia (North Carolina State University), Audrey Coleman (Washington University), Bahrudin Trbalic (Stanford) , Benoit Lott, IN2P3/CNRS, Bindu Rani (NASA GSFC), Boyan A. Hristov (UAH), Brenda L. Dingus (Los Alamos National Lab), Bruno Arsioli (IA, University of Lisbon), C. Michelle Hui (MSFC), Carmelo Sgro' (INFN-Pisa), Carolyn A. Kierans (NASA GSFC), Catherine M. Deibel (LSU), Cecilia Chirenti (UMD/NASA GSFC/CRESST II), Chanda Prescod-Weinstein (U of New Hampshire), Chris Fryer (LANL), Chris Karwin (Clemson University), Christo Venter (North-West University), Colin Clark (Max Planck Institute for Gravitational Physics), Colleen A. Wilson-Hodge (NASA/MSFC), Conor Earley (Northeastern), Constantinos Kalapotharakos (NASA GSFC), Daewon Kim (GSFC), Damiano Caprioli (University of Chicago), Dan Bardayan (Notre Dame), Daniel Kocevski (NASA/MSFC), Daniel Violette (NASA/GSFC, CUA), David Berge (DESY & HU Berlin), David Palmore (LSU), David Paneque (Max Planck Institute for Physics), David Pooley (Trinity), David Smith (LAB, France), Deirdre Horan (LLR, France), Demosthenes Kazanas (UMD/NASA), Denis Bernard (LLR, France), Diego F. Torres (ICREA & Institute of Space Sciences, ICE-CSIC), Dieter Hartmann (Clemson University), Dimitrios Skiathas (Academy of Athens, Patras University), Donggeun Tak (Kyung Hee University), Dustin Swarm (U. Iowa), Ehud Behar (Technion), Elena Orlando, Elisabetta Bissaldi (Politecnico and INFN Bari), Eliza Neights (GWU, NASA GSFC), Elizabeth Ferrara (UMCP), Elizabeth Hays (NASA GSFC), Emily Reily (Louisiana State), Eric Bellm (University of Washington), Erik Blaufuss (University of Maryland), Ermes Aviano (University and INFN, Trieste, Italy), Ettore Bronzini (INAF-OAS), Eugenio Bottacini, Fabian Kislat (University of New Hampshire), Fabio Acero (CNRS), Fausto Casaburo (INAF OAR, INFN Roma Tor Vergata, Sapienza University of Rome), Felix Hagemann (UC Berkeley/SSL), Field Rogers (UC Berkeley/SSL), Filippo D'Ammando (INAF-IRA Bologna), Francesco Longo (University and INFN, Trieste, Italy), Francis Halzen (UW-Madison), Gail McLaughlin (NC State), Gargano Fabio (INFN Bari), George Younes (UMBC/GSFC), Georgia Karagiorgi (Columbia University), Giacomo Principe (University of Trieste), Giovanna Senatore (Stanford University), Grant Sommer (GWU, NASA GSFC), Guillem Martí-Devesa (ICE-CSIC),

Hajime Sotani (Kochi), Haocheng Zhang (UMBC/CRESST II/NASA GSFC), Hendrik Schatz (Michigan State), Henric Krawczynski (WashU), Hiro Tajima (Nagoya Univ.), Hugo Ayala (Temple University), Igor Moskalenko (Stanford), Isabella Sanford (University of Michigan), Israel Martinez-Castellanos (NASA-GSFC/UMD), Jagdish Joshi (ARIES Nainital), James Buckley (WashU), Jamie Holder (U. Delaware), Jan Lommler (JGU Mainz), Janeth Valverde (Marquette University), Jaspreet Randhawa (Mississippi State U.), Jeremy Buhler (Washington University), Jeremy Hare (NASA GSFC/CUA/CRESST II), Jerome Rodriguez (CEA Paris-Saclay), Jiancheng Zeng (Northeastern), Jiancheng(Northeastern), Jimmy DeLaunay (Penn State), Joel B. Coley (Howard University), Johann Cohen-Tanugi (CNRS), John Beacom (Ohio State), John Tomsick (UC Berkeley), John W. Hewitt (University of North Florida), Jon LeyVa (Northeastern Univ.), Jonathan Granot (OUI / GWU), Jooyun Woo (Columbia University), Jordan Stanley (LSU), Jose Luis Contreras González (UCM, Madrid), Josefa Becerra González (IAC, Spain), Joseph Eggen (UMD / NASA GSFC), Judit Pérez-Romero (IFIC UV/CSIC), Judith Racusin (NASA GSFC), Julian Gerber (UC San Diego), Julie McEnery (NASA GSFC), Jung-Tsung Li (Ohio State University), Justin D. Finke (Naval Research Laboratory), Kaya Mori (Columbia University), Kazuhiro Nakazawa (Nagoya U.), Ke Fang (UW-Madison) , Kelly A. Chipps (ORNL), Kelly Malone (LANL), Kelsey Lund (UC Berkeley), Kenji Hamaguchi, Khushboo Sharma (ARIES Nainital), Kohta Murase (Penn State), Koothodil Abhijith Augustine (NTHU), Lea Marcotulli (DESY), Luca Baldini (University and INFN Pisa), Luca Comisso (Columbia University), Lucas D. Smith (UMD/NASA GSFC), Lucas Guillemot, CNRS & University of Orléans (France), M. Nicola Mazziotta (INFN Bari), Maíra Dutra (NASA GSFC), Marco Ajello, Maria Elena Monzani (SLAC), Maria Giovanna Dainotti, Maria Hamilton (Marshall Univ.), Maria Lugaro (Konkoly HUN-REN CSFK), Marianne Lemoine-Goumard (LP2i Bordeaux, France), Marion Sudvarg (Missouri S&T), Mark McConnell (UNH / SwRI), Martin Pohl (U Potsdam / DESY), Matthew Baring (Rice University), Matthew Kerr (Naval Research Laboratory), Mattia Maniscalco (University of Padua and INAF), Michael Kreter (North West University), Michael Kuss (INFN Pisa, Italy), Michael Moss (NASA GSFC), Michael S. Briggs (UAH), Michela Negro (LSU), Miguel Sánchez-Conde (Madrid Autonomous University), Milena Crnogorcevic (Stockholm University), Mohammad Ali Boroumand (LSU), N. Kalantarians Virginia Union University, Naoko Kurahashi Neilson (Drexel University), Naomi Tsuji (ICRR), Nathalie Degenaar (U. of Amsterdam), Neshad Deva Pathirana (MSU/FRIB), Nestor Mirabal (CSST, NASA GSFC), Niccolo' Di Lalla (Stanford University), Nicholas Cannady (NASA GSFC), Nicholas Kirschner, Nicola Omodei (Stanford University), Nicolas Lopez (GWU), Nicole Vassh (TRIUMF), Oindabi Mukherjee (USRA), Oliver J. Roberts (Uni. of Galway, Ireland), Paolo Coppi (Yale), Parshad Patel (Clemson University), Pasquale Lubrano (INFN), Paul O'Brien (University of Leicester), Paul S. Ray (NRL), Payaswini Saikia (Yale University), Paz Beniamini (Open University of Israel), Peter F. Bloser (LANL), Peter Shawhan (Maryland), Peter Veres (UAH), Petra Huentemeyer (Michigan Tech), Pi N.Nuessle (GWU/GSFC), Priyadarshini Bangale (Temple University), Qi Feng (Utah), R. Marc Kippen (Los Alamos National Laboratory), Rachel Hamburg (USRA), Ragandeep Singh Sidhu (Uni of Surrey), Rahul Gupta (NASA GSFC), Rahul Jain (Lawrence Livermore), Ref Bari (Brown University), Regina Caputo (NASA GSFC), Reshmi Mukherjee (Barnard College, Columbia University), Richard Miller (Johns Hopkins APL), Richard S. Woolf (NRL), Roberto Mignani , Rudy Wijnands (University of Amsterdam), Rui Curado Silva (LIP/University of Coimbra, Portugal), Ruslan Konno (Weizmann Institute), Ryan

Ridley (NASA/GSFC), Ryan Seeb (Brown), Sara Capecchiacci (IA-FORTH), Shahrear Khan Faisal (UT Arlington), Shivam Kumar Sharma (NExScI, STIG-NASA), Silvia Manconi (Sorbonne University), Simone Garrappa (Weizmann Institute), Soebur Razzaque (University of Johannesburg), Sophia Haight (UC San Diego), Stefano Ciprini (INFN Rome 'Tor Vergata'), Stefano Germani (Perugia University), Steve DiKerby (Michigan State University), Steven E. Boggs (UCSD), Sujay Mate (NASA/GSFC), Svanik Tandon (Columbia), Tianqi Zhao (UC Berkeley), Tim Linden (Stockholm University), Tom Shutt (SLAC), Tom Vestrand (LANL), Tomas Ahumada (NOIRLab), Tonia M. Venters (NASA GSFC), Tsuguo Aramaki (Northeastern), Tsunefumi Mizuno (Hiroshima University), Tulun Ergin (Wright State University), Tyler Gorda (Ohio State), Tyler Parsotan , V. Ashley Villar (Harvard), Valentina Fioretti (INAF OAS Bologna), Varun Bhalerao (IIT Bombay), Vidushi Sharma, NASA GSFC/UMBC, Vikas Chand (Louisiana State), Vincent Tatischeff (IJCLab), William Cleveland (USRA), Wolfgang Zober (Washington University), Xiaojie Wang (Missouri University of Science and Technology), Yang Sun (Shanghai Jiao Tong Uni), Yasushi Fukazawa (Hiroshima University), Yi-Jung Yang (NYUAD), Yong Sheng (Clemson University), Yoshiyuki Inoue (Shibaura Institute of Technology), Yusuke Suda (Hiroshima University), Zachary Curtis-Ginsberg (UW-Madison), Zorawar Wadiasingh (UMD / NASA GSFC)

## 1. Science Investigation

Gamma-ray science spans all of astrophysics including terrestrial gamma-ray flashes, galactic novae, immense gamma-ray bubbles emanating from the galactic center, diffuse radio galaxies, distant blazars, and extremely energetic gamma-ray bursts (GRBs), as well as the sources of the elements and the counterparts to gravitational waves. The study of these sources was initiated by EGRET[1] and BATSE[2] on board the Compton Gamma-ray Observatory (CGRO, an original Great Observatory) and further enabled by *Fermi*. The legacy of CGRO must continue by expanding on *Fermi*’s success, continuing OSSE’s spectroscopic studies[3] and closing the science gap in the MeV energy range revealed by COMPTEL[4].

Gamma-ray science is key to answering questions raised by Astro 2020. The panel on Compact Objects and Energetic Phenomena identified two science gaps: *What powers the diversity of explosive phenomena across the electromagnetic spectrum?* A gamma-ray flagship mission will directly address this gap. A single mission can study GRBs, blazars, Novae, and the remnants of explosions such as Supernova Remnants (SNRs) and Pulsars[6, 7]. They continued to ask: *Why do some compact objects eject material in nearly-light-speed jets, and what is that material made of?* The emission from relativistic jets peaks in the gamma-ray regime, making gamma rays crucial for uncovering the nature of particle acceleration in blazars, GRBs, and other compact objects [8,9,10]. The panel on Cosmology asked: *What are the properties of dark matter and the dark sector?* Gamma-rays are a unique probe of dark matter phase space. Several possibilities produce gamma rays from either self-annihilation or other interactions with fields and particles. Some of the most stringent limits on dark matter are from gamma rays[11]. They also asked: *What physics drives the cosmic expansion and the large-scale evolution of the universe?* An MeV mission could unveil high redshift blazars and GRBs that are hidden from our most powerful telescopes since gamma-ray photons do not interact with matter as efficiently as other wavelengths of light. Finally, the panel on Galaxies asked: *How do supermassive black holes form and how is their growth coupled to the evolution of their host galaxies?* *Fermi* detected thousands of diverse massive black holes and the study of these as a population has informed us of how they interact with their environments[10]. There is a unique opportunity to expand into the MeV range where we expect to find thousands of more objects; including the sources of astrophysical neutrinos[12]. An order of magnitude improvement in science return requires instrumentation far beyond current mission capabilities and points to the need for significant investment.

*The gamma-ray community has coalesced around five core, revolutionary and ground-breaking objectives only achievable in a strategic scale observatory:*

**We can understand relativistic jets, how and where they emerge, how they are sustained and how they ultimately decline.** Blazars are jetted active galaxies with one jet Doppler boosted toward Earth, magnifying the primary emission region located near the base of the jet. From them, we can learn about the active phase of galaxy evolution - how high-accretion rates and the redistribution of energy into intergalactic space impact the co-evolution of galaxies and supermassive black holes. Some blazars have undetermined high-energy processes that peak in the MeV-GeV. Theorists predict inverse Compton emission from purely leptonic jets, which are more energy efficient. However, the detection of blazar associated neutrinos suggests that some blazars accelerate protons. The characterization of the high-energy process(es) in blazars is significantly constrained with MeV polarization because hadronic emission is expected to be more polarized than inverse Compton, and jet composition is directly tied to the jet-launching mechanism and jet evolution for active galaxies. Blazars are a key probe of supermassive black hole growth during the active galaxy phase, and redistribute energy in intergalactic space.

**We will determine the growth and formation of supermassive black holes.** Mergers are a primary growth pathway for supermassive black holes across cosmic time, and the source of the nano-Hertz gravitational wave background. A pulsar timing array (PTA) uses an array of pulsars as clocks to serve as a gravitational wave detector with baselines long enough to be sensitive to supermassive black hole mergers ($>10^6$ $M_\odot$), which may have wavelengths >1 yr. A gamma-ray PTA has continuous full sky coverage with low systematics. Extending the gamma-ray PTA network out to the edge of our Galaxy with thousands of pulsars would give projected performance of $A_{GW} \sim 10^{-15}$ at 1 $yr^{-1}$ in about a decade[5], with superior sensitivity at lower frequencies where the gravitational background’s spectrum may turnover. PTAs make fundamentally multimessenger measurements because they use gamma-rays to detect the millisecond pulsars, which in turn are a gravitational wave detector with a galactic baseline.

**We can reveal the origins and mechanisms of cosmic explosions.** Critical questions remain in our study of GRBs which require new instrumentation and a new mission. There is a gap in our understanding about the true nature of the emission mechanisms, how that relates to their progenitors and how jets are launched. While additional sensitivity in the 0.1 - 10 MeV band is needed to gather more physical insight into the central engine, the critical improvement is in localization. Better localizations (on the order of arcminutes) allow for combining gamma-ray measurements with other messengers and wavelengths. Combining gamma-rays with cosmic-ray and neutrino observations will constrain particle acceleration mechanics. Using localizations for follow-up will identify the progenitors of GRBs and how different progenitors (e.g. magnetar engines, accretion disk engines, black hole spin engines) impact jet properties. Detailed multiwavelength follow-up enabled by well-localized gamma-ray detections will further probe the jet-structure of gravitational wave events. Finally, improved localizations are critical to obtain redshifts for distant GRBs, probing older star populations.

**We will understand element formation and the energetic role of Cosmic Ray outflows.** Measurements of gamma-ray lines uniquely probe isotopic abundances in astrophysical sources, not achievable in other wavebands. By increasing the sensitivity over the current generation of facilities, we can use diffuse emission, transients, and individual star formation regions to probe the isotopes created in massive stars and SNe. A longer term goal is to probe element formation in an individual supernova remnant by developing technology capable of high angular resolution in the gamma rays. Elements are necessary for the formation of life and directly inform other NASA Astrophysics priorities, ‘How did we get here?’ and by extension ‘Are we alone?’ They are formed in energetic explosions accessible to MeV gamma rays.

**We will probe extreme environments, underlying populations, and the intervening Universe.** The MeV and GeV bands are prime regions for the exploration of fundamental physics. Two examples of fundamental physics topics uniquely addressed are magnetic photon splitting and indirect dark matter searches. Photon splitting is theoretized to occur in extreme magnetic environments, such as those of a magnetar, and points to QED phenomena. These are only observable in the MeV regime. Dark matter pervades the universe, but has never been directly observed. It is fundamentally tied to the formation of structure in the universe and informs basic elements beyond standard model particle physics. Searches for dark matter signatures in the GeV regime with *Fermi* have significantly constrained models, but we have not found it and discovery space remains, requiring higher sensitivities, lower energies and better angular resolution to disentangle astrophysical signals from the remaining dark matter. Gamma-ray measurements of a population of blazars at a range of redshifts will allow us to characterize star-formation history through cosmic time.

## 2. Science Table

| Science Objectives | Physical Parameters | Observables | Potential Challenges |
| --- | --- | --- | --- |
| *Determine the jet-launching mechanism in active galaxies* | *Characterize the particle composition of blazar jets* | *Survey at $10^{-13}$ erg/s/$cm^2$ in 1 week (100 keV -10 GeV), Compton pol. deg. <10% MDP* | *Relatively low photon rates and the short timescale variability of blazars limit measurement accuracy and precision. Sensitivity should be high enough to measure polarization during a typical quiescent period for a statistically significant number of blazars.* |
| *Observe supermassive black hole binary mergers* | *Characterize masses and frequency of events using a GeV pulsar timing array* | *All-sky monitoring for Galactic disk pulsars at 100 MeV -10 GeV, <30* µs timing | *Monitoring pulsars out to the edge of the Galaxy with sufficient timing resolution to employ them as a PTA requires higher continuum sensitivity than current missions provide (Grasp/Acceptance ~ 50 $m^2$ x sr at 1 GeV).* |
| *Identify the progenitor population that launches jets through localization to characterize the explosive engine of Gamma-ray Bursts* | *Identify particle acceleration processes, characterize plasma morphology of explosion with temporal variability* | *All-sky monitoring keV-GeV, timing: <10 µs res., <30 µs accuracy, $10^{-8}$ erg $cm^2$ fluence limit, arcmin ang. resolution* | *Characterization of GRBs is tied to coordination between observatories. Work has now been done to create a productive and well connected followup community. The advent of AI shows promise for onboard processing of event alerts to coordinate directly between future facilities faster. Fast alerts will rely on efficient data downlink rates, which are likely to be provided by commercial vendors for future missions.* |
| *Determine* | *Measure-* | *< 1% energy* | *May require the development of focusing* |
| *element formation and the energetic role of Cosmic Ray outflows.* | *ment of nucleo-synthesis products* | *res. 50 keV to 10 MeV, 10 arcsec ang. res., line sensitivity of $10^{-8}$ ph/s/cm$^2$* | *optics to achieve the high angular resolution in order to characterize the morphology of plasma in individual objects. The advancement of Compton detectors in recent years addresses the detector component required for the high energy resolution.* |
| *Testing fundamental physics* | *Photon splitting in extremely magnetic environments*<br><br>*Dark matter with spatial searches in new regimes* | *<5 deg. 50 keV to 10 MeV $10^{-13}$ erg/s/cm$^2$/yr, <15% MDP*<br><br>*DM: < 0.1 deg. ang. res. 10 MeV - 10 TeV; <10% MDP* | *Requires higher sensitivity observations of a magnetar in the MeV. Previous missions have not been sufficiently sensitive in this band, but emerging technologies are poised to address it.*<br><br>*Dark matter has not previously been directly observed and predictive models diverge. Expanding capabilities into higher sensitivity and lower energy bands will expand the accessible phase space.* |

## 3. Instrumentation Description

*The science cases spearheaded by the gamma-ray community have distinct requirements and we are requesting at least one trade space study to optimize the instrument(s) design and mission architecture for the best scientific return within the NASA strategic portfolio.*

Active research across the gamma-ray community over the past decade has produced a set of mature large instrumentation concepts suitable for a strategic observatory (eASTROGAM[6], AMEGO[7], GRAMS[13], and APT[14]), several explorer sized missions [15 - 27], and exciting potential approaches in development [28 - 52] to expand capabilities for use in space missions across the MeV and GeV bands and answer the key questions above. Several instrumental approaches have been explored for wide-field large area MeV imaging spectroscopy concepts. Working prototypes and test flights have developed instruments that at the probe scale can provide more than an order of magnitude increase in sensitivity over previous telescopes in the energy range from ~0.1 to ~10 GeV. These concepts aim to provide detections, monitoring and spectral studies for numerous objects across the sky. Concepts in this energy band typically have the additional ability to conduct exploratory research in measurements of gamma-ray lines and polarization. COSI [53] will expand on the legacy of OSSE as a pathfinder, by leveraging a robust technology and ballooning program to focus on MeV lines and polarization (ARCTIS; see separate ASTRA submission). Several teams are pushing concepts forward to take this even further. The technology is there and the science questions exist, it just demands study and execution to optimize the science cases, determine the best instrument to achieve them, and provide the resources to develop the hardware.

MeV and GeV instruments use a combination of shadowing techniques for transient monitoring and spectroscopy, and Compton scattering and pair production to provide good angular resolution and spectroscopic capabilities. These interactions naturally provide a very wide, instantaneous field-of-view. They overcome the challenges of low efficiencies with sufficient detector area and distinguish large particle and instrumental backgrounds using controls to account for systematics. Studies over the past two decades have tackled these issues. Technical innovations in sensors and readout have increased the capability of MeV instrumentation. Configurations capable of recording pair production interactions can extend the range of the instrument into the GeV, allowing important overlap with objects observed by *Fermi* LAT. The technology components needed for this type of instrument have been developed through prototypes that have conducted beamline tests and suborbital flights in some configurations or have near-term plans to do so in others. Most gamma-ray instruments necessarily use combinations of detector technologies (solid state, scintillators, etc.).

No single instrument concept can completely answer all of the questions posed above and an ASTRA study is needed to determine the optimal path forward. A trade study may recommend a large survey mission in the near term and develop imaging technology for a future mission via directed funding paths. Within that scope, a possible path is a flagship similar to CGRO that contains multiple instruments each observing the gamma-ray sky in a unique way spanning spectroscopy, polarimetry, and all-sky sensitivity. Alternatively, we could follow the example of *Fermi* and combine, at the probe level, two instruments. The study might also come to the conclusion that a single very powerful instrument is the best path forward.

## 4. Mission Implementation

The final trade is to determine the instrument or suite of instruments that leverages our current technological possibilities to best answer the questions that gamma-ray observations are uniquely equipped to answer. This can then be placed into the context of the current portfolio and budgets of NASA SMD. The ultimate goal is to identify how we want to address the questions and highlight the technology gaps we must fill to get there. This study would focus the community on the path towards answering the key questions. We have started this process via prior studies [5,6] and community SAGs (FIGSAG, FLAGSAG, and Isotopes SAG) and the ASTRA call is arriving at the right time to take the outputs of those studies and develop a strong mission to continue NASA’s leadership in gamma-ray astrophysics.

The final class of mission and instrument design would dictate the mission but there are a few things that are critical for gamma-ray astrophysics. Most of the observables point to a mission that provides a survey of the sky with a good uniformity and sufficient depth and cadence to provide the persistent, periodic and transient targets needed to fulfill the science objectives. There are a few observables that would require pointing to specific locations in the sky but this could be accommodated with a custom concept of operations plan. Community science participation through analysis of the data, correlated observations, and theoretical and interpretive work would form a central piece of the mission plan.

This concept is envisioned as a 5 year mission to reach necessary survey sensitivity, span enough time to encounter rare, but important gamma-ray transients; and provide a long enough PTA baseline. A trade space study could consider orbital locations in optimizing the field-of-view, background rates, and communication needs of the highest priority science objectives.

High-precision pointing accuracy for the observatory is not necessary for the survey science cases, but accurate knowledge of the observatory position and the timing of events in the data stream is important for some science questions. The ability to identify and communicate high interest scientific events rapidly is a high priority for transient science. Efficient onboard processing and data compression are important for maximizing scientific output. AI driven, onboard event reconstruction could be used if this technological gap is filled.

The data processing used for gamma-ray instrumentation in the MeV and GeV ranges requires specialized handling to reconstruct and classify. The general simulation packages, algorithms and procedures needed for that have been developed for flown or in-development missions, e.g., Fermi-LAT and COSI, and more specialized cases are in use for prototype studies exploring variations in the instrument configuration.

There has been strong engagement among national labs and across the international community in developing concepts for an instrument and mission of this type. Partnerships are possible in various aspects of instrument development depending on the technical approach as well as in the development of data products and science. Technology development studies in this area have made highly effective use of capabilities developed for particle physics instrumentation and built on the heritage of previous instruments. There is an opportunity to partner with the private sector on novel data reconstruction methods.